\documentclass{aa}  

\usepackage{xcolor}

\usepackage{ulem}

\usepackage{upgreek}
\usepackage{float}
\usepackage{textcase}
\usepackage{graphicx}
\usepackage{xcolor}
\usepackage{soul} 
\usepackage{txfonts}
\usepackage{lipsum}
\usepackage{amsmath}
\usepackage{subcaption}         
\usepackage{lscape}             
\usepackage{placeins}           
\usepackage{natbib}
\usepackage{tabularx}
\usepackage{makecell}
\usepackage{geometry} 
\usepackage{booktabs} 
\usepackage{array} 
\usepackage{amsmath} 
\usepackage[colorlinks=true,
            linkcolor=blue,
            citecolor=blue,
            urlcolor=blue,
            bookmarks=true,
            bookmarksopen=true]{hyperref}
\bibpunct{(}{)}{;}{a}{}{,}

\begin{document}

    \title{SN\,2025cfc: A Type IIP supernova 
    in UGC\,5695 with dense circumstellar medium
    }


%

    \author{Xiaohan Chen\inst{1,2}
        \and Ning-Chen Sun\inst{1,2,3}\fnmsep\thanks{Email: sunnc@ucas.ac.cn}
        \and Beichuan Wang\inst{2,1}
        \and Qiang Xi\inst{1,2}
        \and Chun Chen\inst{4,5,6}
        \and Ping Chen\inst{7,8}
        \and Zhen Guo\inst{9,10}
        \and Wenxiong Li\inst{2}
        \and Xinyue Li\inst{1,2}
        \and Fr{\'e}d{\'e}rick Poidevin\inst{11,12}
        \and C{\'e}sar Rojas-Bravo\inst{1,2}
        \and Ezequiel Treister\inst{13}
        \and Anyu Wang\inst{1,2}
        \and Lingzhi Wang\inst{14,10}
        \and Zi-Yang Wang\inst{1,2}
        \and David Aguado\inst{11,12}
        \and Ismael P{\'e}rez-Fournon\inst{11,12}
        \and David L{\'o}pez Fern{\'a}ndez-Nespral\inst{11,12}
        \and Alicia L{\'o}pez-Oramas\inst{11,12}
        \and Zexi Niu\inst{1,2}
        \and Yanan Wang\inst{2}
        \and Justyn R. Maund\inst{15}
        \and Klaas Wiersema\inst{16}
        \and Dan Jarvis\inst{17}
        \and Yiming Mao\inst{2,1}
        \and Junjie Jin\inst{2}
        \and Yu Zhang\inst{2}
        \and Min He\inst{2}
        \and Haiyang Mu\inst{2}
        \and Jie Zheng\inst{2}
        \and Franz Bauer\inst{13}
        \and Jennifer Chacon\inst{18}
        \and Jia-Sheng Huang\inst{10,19}
        \and Samaporn Tinyanont\inst{20}
        \and Krittapas Chanchaiworawit\inst{20}
        \and Kanthanakorn Noysena\inst{20}
        \and Hong Wu\inst{2,1,3}
        \and Jifeng Liu\inst{2,1,3}
        }

    \institute{
            School of Astronomy and Space Science, University of Chinese Academy of Sciences, Beijing 100049, China
            \and National Astronomical Observatories, Chinese Academy of Sciences, Beijing 100101, China
            \and Institute for Frontiers in Astronomy and Astrophysics, Beijing Normal University, Beijing, 102206, China
            \and School of Physics and Astronomy, Sun Yat-sen University, Zhuhai 519082, China
            \and CSST Science Center for the Guangdong-Hong Kong-Macau Greater Bay Area, Sun Yat-sen University, Zhuhai 519082, China
            \and Dipartimento di Fisica, Universit{\`a} di Napoli “Federico II”, Compl. Univ. di Monte S. Angelo, Via Cinthia, I-80126 Napoli, Italy
            \and Institute for Advanced Study in Physics, Zhejiang University, Hangzhou 310058, China 
            \and Institute for Astronomy, School of Physics, Zhejiang University, Hangzhou 310058, China
            \and Instituto de F{\'i}sica y Astronom{\'i}a, Universidad de Valpara{\'i}so, ave. Gran Breta{\~n}a, 1111, Casilla 5030, Valpara{\'i}so, Chile
            \and Chinese Academy of Sciences South America Center for Astronomy (CASSACA), National Astronomical Observatories, CAS, Beijing 100101, China
            \and Instituto de Astrof{\'i}sica de Canarias, V{\'i}a L{\'a}ctea, 38205, La Laguna, Tenerife, Spain
            \and Universidad de La Laguna, Departamento de Astrof{\'i}sica, 38206, La Laguna, Tenerife, Spain
            \and Instituto de Alta Investigaci\'on, Universidad de Tarapac\'a, Casilla 7D, Arica, Chile
            \and College of Science, Hainan Tropical Ocean University, Sanya 572022, China
            \and Department of Physics, Royal Holloway, University of London, Egham TW20 0EX, United Kingdom
            \and Centre for Astrophysics Research, University of Hertfordshire, Hatfield AL10 9AB, UK
            \and Astrophysics Research Cluster, School of Mathematical and Physical Sciences, University of Sheffield, Sheffield S3 7RH, UK
            \and Instituto de Astrof{\'i}sica, Facultad de F{\'i}sica, Pontificia Universidad Cat{\'o}lica de Chile, Campus San Joaqu{\'i}n, Av. Vicu\~na Mackenna 4860, Macul Santiago 7820436, Chile
            \and Harvard-Smithsonian Center for Astrophysics, 60 Garden Street, Cambridge, MA 02138, USA
            \and National Astronomical Research Institute of Thailand, 260 Moo 4, Donkaew, Maerim, Chiang Mai 50180, Thailand
            \\}
            
    \date{Received September 30, 20XX}

    
    \abstract 
    {
    Type IIP supernovae (SNe~IIP) are among the most common core-collapse supernovae (CCSNe). They are widely believed to originate from red supergiants (RSGs), some of which may shed substantial material and form a circumstellar medium (CSM) during the late stages of their lives. The properties of this CSM provide key constraints on the late-stage evolution of RSGs.
    We present optical photometry and spectroscopy of a SN~IIP, SN\,2025cfc. The photometry covers from a few days after explosion to $\sim300$ days, and the spectroscopy spans from several days after explosion to $\sim145.4$ days. 
    SN\,2025cfc exhibits a peak absolute magnitude of $M_V=-17.23\pm0.54$ mag and has a plateau lasting for $96.7\pm3.1$ days. 
    The early spectra show a blue continuum with several broad, weak Balmer P-Cygni profiles and some flash-ionization features. As the supernova evolves, the Balmer lines become more prominent, and several metal lines emerge during both the plateau and nebular phases.
    These well-sampled photometric and spectroscopic data allow us to characterize the explosion properties of SN 2025cfc. 
    The $^{56}$Ni mass estimated from the tail luminosity and the NMS relation is $0.05\pm0.01$ $M_\odot$. 
    The explosion energy inferred from the radiation-hydrodynamic modelling is $0.8_{-0.15}^{+0.20}$ foe (1 foe = $10^{51}$ erg). 
    We infer a progenitor mass of $10.0_{-0.5}^{+3.0}$ $M_\odot$ from the nebular spectrum, radiation-hydrodynamic modelling and scaling relations.
    The light curve of SN\,2025cfc shows an early excess that cannot be reproduced by bare RSG models. By including a CSM shell adjacent to the stellar surface in the model, we successfully reproduce the observed light curve.
    We estimated a CSM mass of $0.315_{-0.05}^{+0.025}$ $M_\odot$ and an outer CSM radius of $\sim800$ $R_\odot$ from the radiation-hydrogynamic modelling. This suggests that the progenitor experienced enhanced mass loss before it exploded.
    } 

    \titlerunning{SN\,2025cfc}
    \authorrunning{Xiaohan Chen, Ning-Chen Sun, and et el.}
    \maketitle
    \nolinenumbers


\section{Introduction}

A star with a zero-age main sequence (ZAMS) mass exceeding $\sim8$ $M_\odot$ sequentially burns hydrogen, helium, carbon, oxygen, silicon, and so on, ultimately forming an iron core. The star ultimately assumes a stratified, onion-like configuration, comprising, from centre to surface, an iron core and successive shells of silicon/sulphur, oxygen, neon/magnesium, carbon/oxygen, helium, and hydrogen \citep{Jerkstrand_2011}. 
Upon the collapse of the iron core, the inner core rebounds and drives an outward-propagating shock, eventually leading to a core-collapse supernova (CCSN) and leaving behind a neutron star or a black hole. 

Type IIP supernovae (SNe~IIP) are one of the most common subtypes of CCSNe. 
The typical explosion energies, nickel masses, and ZAMS masses span $0.10-4.43$ foe (1 foe = $10^{51}$ erg), $0.001-0.222$ $M_\odot$, and $8.5-16.5$ $M_\odot$, respectively \citep{Smartt_and_Eldridge_2009,Das_2026}.
SNe~IIP are characterized by a plateau in their light curve that lasts $\sim100$ days \citep{Arcavi_2017}, resulting from the hydrogen recombination of the massive hydrogen-rich envelope. The early-time optical spectra of SNe~IIP are generally characterized by strong, broad P-Cygni profiles of H$\alpha$, accompanied by lines of singly ionized metals including Ca~II~H\&K, Fe~II, and Sc~II. As the plateau phase comes to an end, forbidden emission features such as [Ca~II]~$\uplambda\uplambda$7291, 7324 and [O~I]~$\uplambda\uplambda$6300, 6364 gradually appear and become prominent \citep{Filippenko_1997}. 

Red supergiants (RSGs) with massive hydrogen-rich envelopes are generally regarded as the progenitors of SNe~IIP \citep{Grassberg_1971,Chevalier_1976,Falk_1977,Arnett_1980}. 
RSG progenitors have been directly detected in a number of cases \citep{Smartt_2004,Maund_2013,Niu_2023_2023ixf,Hong_2024_2024ggi_progenitor_mass,Zhao_2025_2009ib_2012ec,VanDyk_2026,Teixeira_2026}.
However, the upper mass limit of progenitors derived from direct detections lies below theoretical expectations \citep[the "RSG problem",][]{Smartt_2009}. 
Recent studies indicate that binary systems can also produce SNe~IIP \citep{Zapartas_2019,Niu_2026_2018gj}, adding to the diversity of their progenitor channels.

Massive stars shed a large amount of material during the late stages of their lives, leading to the formation of a circumstellar medium (CSM) \citep{Smith_2014}. 
The shock-breakout flash ionizes the surrounding dense CSM, and the subsequent recombination can produce narrow emission lines in the early spectra ($\lesssim 10$ days after explosion), namely the "flash features" \citep{Khazov_2016,Dubey_2026_2023zcu,SN_2024cldKillestein_2026,SN2021aaev_Hu_2026,Cai_2026,GalYam_2014,Yaron_2017,Bruch_2023,Jacobson-Galán_2024}. 
In addition, 
the interaction between ejecta and CSM 
may produce early excess flux in the light curves \citep{Garnavich_2016,Kozyreva_2022}. 
The typical mass-loss rates of RSGs range from approximately $10^{-9}$ $M_\odot$ yr$^{-1}$ to $10^{-5}$ $M_\odot$ yr$^{-1}$ \citep{Antoniadis_2024}. 
However, some massive stars may experience enhanced mass loss in the final stage of their evolution \citep{Smith_2014,Quataert_2012,Shiode_2014,Quataert_2016,Jacobson_2022}, which can create a dense CSM around them. 
Studying the properties of the CSM provides a probe of pre-SN mass loss and eruptive activity. 
Nevertheless, the origin of the CSM remains debated, making a detailed study of its properties essential. In particular, constraining these properties in Type\,IIP\,SNe is key to understanding the evolution of RSGs in their final stages.



\begin{figure}[ht!]
    \centering
    \includegraphics[width=\columnwidth]{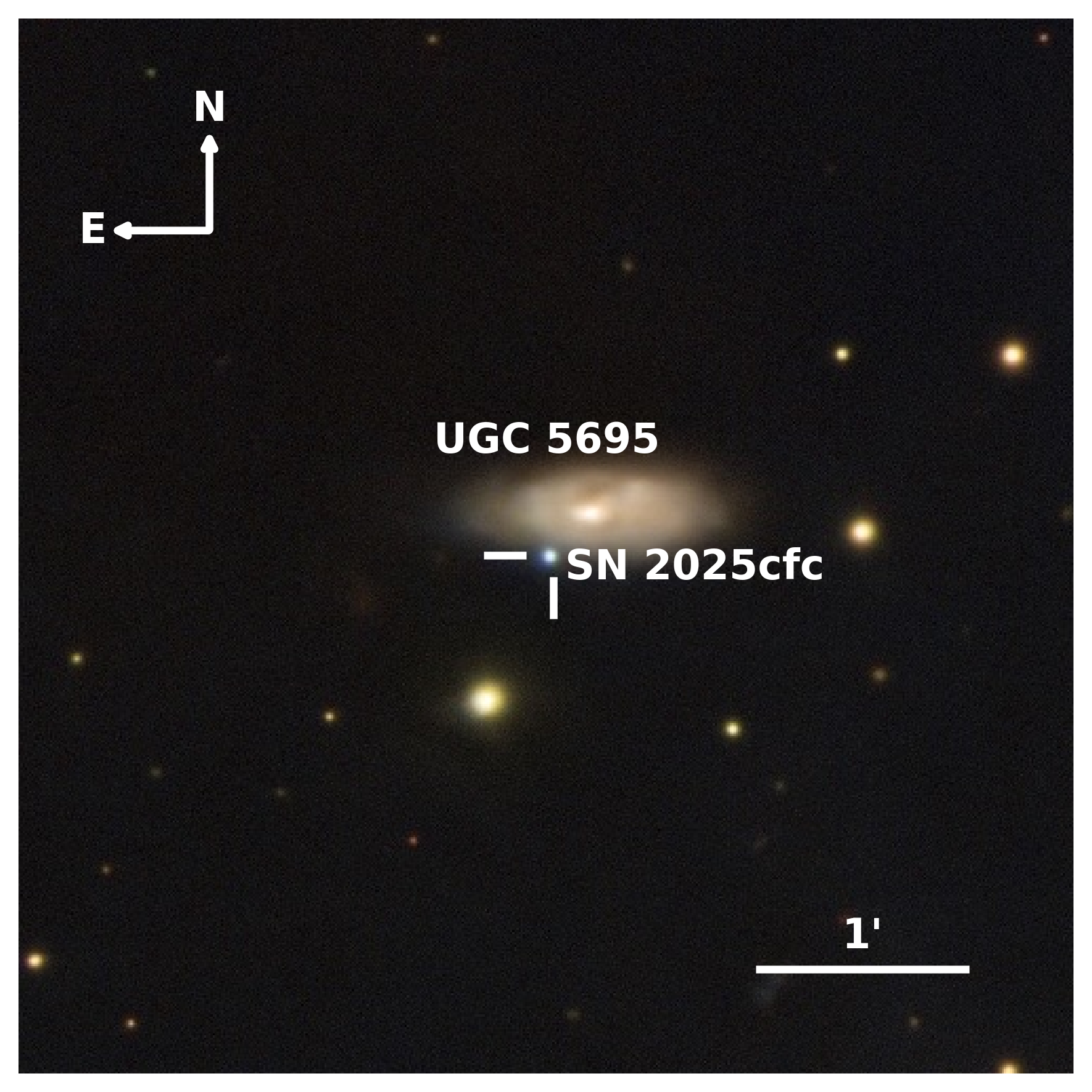}
        \caption{
            SN\,2025cfc and its host galaxy UGC\,5695. Shown is an RGB composite assembled from the Thai Robotic Telescope $B-$, $V-$, and $R-$band exposures at $t = 6.6$ days after the explosion.}
        \label{sn2025cfc}
\end{figure}

SN\,2025cfc is a nearby SN~IIP in UGC~5695, discovered by \cite{2025TNSTR.703....1R} on 2025 February 20.90517 UT (MJD = 60726.91) with an apparent magnitude of 17.75 in the \textit{L}-GOTO band, as shown in Figure~\ref{sn2025cfc}. 
SN\,2025cfc was then classified as a Type II SN, as reported by \cite{2025TNSCR.731....1C}.
As will be discussed in this paper, SN\,2025cfc shows evidence of CSM interaction in its light curve. 
This makes SN\,2025cfc a valuable target for studying the properties of the CSM and pre-SN activity.

In this paper, we present photometric and spectroscopic observations of SN\,2025cfc. 
The structure of this paper is as follows. In Section~\ref{obs}, we present the photometric and spectroscopic observations of SN\,2025cfc. Section~\ref{basic_par} describes its distance, extinction and explosion epoch. In Section~\ref{photo}, we discuss the high temporal resolution light curves and photometric analysis, while Section~\ref{spec} presents the spectroscopic analysis. In Section~\ref{model}, we present and discuss the result of radiation-hydrodynamic modelling. We summarize our findings in Section~\ref{sum}.

\section{Data and Reduction} \label{obs}


We conducted the multi-band photometric monitoring campaign of SN\,2025cfc with the Thai Robotic Telescope (TRT) network\footnote{\url{https://trt.narit.or.th/}}, the Liverpool Telescope \citep[LT,][]{LT} , the Xinglong 60-cm telescope \citep[XL-60,][]{Mu_2024} and the Xinglong 35-cm telescope (XL-35) from $t=3.5$ days to $t=324.5$ days. The observations cover the \textit{U}, \textit{B}, \textit{V}, \textit{R}, \textit{I} and \textit{g}, \textit{r}, \textit{i} bands. 
All images were first pre-processed using standard reduction routines, such as bias subtraction and flat-field correction. 
The photometry was performed using the Automated Photometry of Transients \citep[AUTOPHOT,][]{autophot}, an automated pipeline designed for rapid photometry of astronomical transients. 
We also observed SN\,2025cfc with Swift and obtained UVOT data with the \textit{UVW2}, \textit{UVM2}, and \textit{UVW1} filters\footnote{\url{https://www.swift.ac.uk/archive/selectseq.php?tid=00019573&source=obs&name=SN2025cfc&reproc=1&referer=portal}} \citep{Swift/UVOT}. Aperture photometry was performed using High-Energy Astrophysics software (HEASoft\footnote{\url{https://heasarc.gsfc.nasa.gov/docs/software/heasoft/}}) with a 3" extraction radius. Host-galaxy background flux was subtracted using template images taken after the SN had faded. 
We further obtained GOTO observations of this supernova. GOTO \citep[the Gravitational-wave Optical Transient Observer;][]{Steeghs_goto,Dyer_goto}, observed this supernova as part of its sky surveys as well as through serendipitous observations done as part of follow-up of GRB triggers \citep[e.g.][]{Kumar_goto}. GOTO  is a wide-field survey facility designed to perform rapid optical follow-up of gravitational-wave events and a variety of other transient phenomena including supernovae \citep[e.g.][]{Godson_goto}. GOTO observed using a wide $L$ band filter \citep[$\approx 400-700$ nm;][]{Steeghs_goto}. Photometry was performed on template-subtracted difference images, using the GOTO forced photometry server.
In addition, we obtained ATLAS and ZTF data for SN\,2025cfc using their forced-photometry services \citep{ATLAS,ZTF}. 
The photometric results are listed in Table~\ref{phot_log}.

\begin{table}[ht]
\caption {Ultraviolet-optical photometric results of SN\,2025cfc.}
\label{phot_log} 
\centering
\renewcommand{\arraystretch}{1.4}
\addtolength{\tabcolsep}{-3pt}
\begin{tabular}{c c c c c c}
\hline\hline             
MJD & Phase & Filter & Magnitude & Uncertainty & Instrument \\         
\hline
60724.64 & -0.91 & \textit{o} & $>$ 21.20 & -- & ATLAS\\
60726.50 & 0.95 & \textit{o} & 20.34 & 0.21 & ATLAS\\
60726.91 & 1.36 & \textit{L} & 17.75 & 0.05 & GOTO\\
60727.49 & 1.94 & \textit{o} & 17.08 & 0.02 & ATLAS\\
60728.38 & 2.83 & \textit{o} & 16.59 & 0.01 & ATLAS\\
60728.54 & 2.99 & \textit{L} & 16.31 & 0.01 & GOTO\\
60728.94 & 3.39 & \textit{c} & 16.22 & 0.01 & ATLAS\\
60729.05 & 3.50 & \textit{B} & 16.39 & 0.01 & TRT\\
60729.05 & 3.50 & \textit{B} & 16.40 & 0.01 & TRT\\
60729.05 & 3.50 & \textit{B} & 16.38 & 0.01 & TRT\\
60729.05 & 3.50 & \textit{V} & 16.29 & 0.01 & TRT\\
60729.06 & 3.51 & \textit{V} & 16.29 & 0.01 & TRT\\
60729.06 & 3.51 & \textit{V} & 16.24 & 0.01 & TRT\\
60729.06 & 3.51 & \textit{R} & 16.27 & 0.02 & TRT\\
60729.06 & 3.51 & \textit{R} & 16.26 & 0.02 & TRT\\
\hline
\end{tabular}
\tablefoot{
We only show the first 15 rows; the full table is available online. 
Magnitudes are reported in the default photometric systems: Johnson-Cousins \textit{UBVRI} and Swift/UVOT bands are calibrated in the Vega system, whereas SDSS \textit{gri} and ATLAS \textit{c} and \textit{o} bands are calibrated in the AB system. The phase represents days relative to the date of explosion, $t_0=60725.55$ MJD.
}
\end{table}



We conducted the spectroscopic monitoring of SN\,2025cfc from $t=3.4$ days to $t=145.4$ days with the Liverpool Telescope \citep[LT/SPRAT,][]{LT,LT_SPRAT_pipeline}, the Xinglong 2.16-m telescope \citep[XL-216/BFOSC,][]{XL216} and the ESO Very Large Telescope \citep[VLT/FORS2,][]{VLT_FORS}. 
The LT observations were performed with the SPRAT spectrograph covering a wavelength range of 4020--7960 \AA, yielding a spectral resolution of \(R \approx 300\), with a total exposure time of 600 s.
The XL-216 observations were performed with the BFOSC spectrograph using the G4 grism and the 2.3$^{\prime\prime}$ slit, yielding a spectral resolution of $R \approx 250-320$, with a total exposure time of 3300 s.
The VLT/FORS2 observation was performed with the GRIS\_300V grism with a 1.0$^{\prime\prime}$ slit, yielding a nominal spectral resolution of \(R \approx 440\), with a total exposure time of 500 s.
The data reductions of LT and VLT were performed with their standard pipelines.
The data reduction of XL-216 was performed with standard IRAF routines. 
We also obtained a spectrum from Transient Name Server (TNS), taken with SOAR/Goodman on 2025 February 22 (UT) \citep{flash_features_of_SN2025cfc}.
The log of all spectroscopic observations is listed in Table~\ref{spec_log}.

\begin{table}[ht]
\caption {Spectroscopic observation of SN\,2025cfc.}
\label{spec_log} 
\centering
\renewcommand{\arraystretch}{1.5}
\setlength{\tabcolsep}{3pt}
\begin{tabular}{ccccc}
\hline\hline             
MJD & Phase & Grism & Spectral range & Instrument\\
\hline
    60728.1 & 2.6 & & $3200-9000$ & SOAR/Goodman\\
    60729.0 & 3.4 & & 4020 -- 8100 & LT/SPRAT\\
    60729.6 & 4.0 & 385LP$+$G4 & 3700 -- 8800 & XL-216/BFOSC\\
    60730.0 & 4.5 & & 4020 -- 8100 & LT/SPRAT\\
    60730.8 & 5.2 & 385LP$+$G4 & 3700 -- 8800 & XL-216/BFOSC\\
    60731.0 & 5.4 & & 4020 -- 8100 & LT/SPRAT\\
    60731.8 & 6.2 & 385LP$+$G4 & 3700 -- 8800 & XL-216/BFOSC\\
    60731.9 & 6.4 & & 4020 -- 8100 & LT/SPRAT\\
    60732.9 & 7.4 & & 4020 -- 8100 & LT/SPRAT\\
    60738.7 & 13.2 & 385LP$+$G4 & 3700 -- 8800 & XL-216/BFOSC\\
    60751.0 & 25.5 & & 4020 -- 8100 & LT/SPRAT\\
    60757.9 & 32.4 & & 4020 -- 8100 & LT/SPRAT\\
    60759.9 & 34.4 & & 4020 -- 8100 & LT/SPRAT\\
    60760.9 & 35.3 & & 4020 -- 8100 & LT/SPRAT\\
    60764.6 & 39.0 & 385LP$+$G4 & 3700 -- 8800 & XL-216/BFOSC\\
    60768.5 & 42.9 & 385LP$+$G4 & 3700 -- 8800 & XL-216/BFOSC\\
    60769.5 & 44.0 & 385LP$+$G4 & 3700 -- 8800 & XL-216/BFOSC\\
    60770.9 & 45.4 & & 4020 -- 8100 & LT/SPRAT\\
    60778.9 & 53.4 & & 4020 -- 8100 & LT/SPRAT\\
    60779.5 & 54.0 & 385LP$+$G4 & 3700 -- 8800 & XL-216/BFOSC\\
    60785.9 & 60.4 & & 4020 -- 8100 & LT/SPRAT\\
    60792.9 & 67.4 & & 4020 -- 8100 & LT/SPRAT\\
    60812.6 & 87.0 & 385LP$+$G4 & 3700 -- 8800 & XL-216/BFOSC\\
    60871.0 & 145.4 & & 3300 -- 11000 & VLT/FORS2\\
\hline
\end{tabular}
\tablefoot{
The phase represents days relative to the date of explosion, $t_0=60725.55$ MJD. Spectral ranges are given in \AA.
}
\end{table}

\section{Basic parameters of SN 2025cfc} \label{basic_par}

\subsection{Distance}

The host galaxy of SN\,2025cfc is UGC\,5695, classified as an Sc C galaxy. 
The redshift is $z=0.009792\pm0.0000132$, as reported by the NASA/IPAC Extragalactic Database (NED). This value is derived from spectroscopic observations obtained by the Sloan Digital Sky Survey Data Release 13\footnote{\url{http://www.sdss.org/dr13/data_access/bulk/}}. 
The distance is $45.3_{-10.0}^{+12.8}$ Mpc according to the Extragalactic Distance Database (EDD)\footnote{\url{http://edd.ifa.hawaii.edu/CF3calculator/}}, 
which is estimated by Tully-Fisher relation measurement based on photometry at 3.6 $\mu$m with \textit{Spitzer} Space Telescope \citep{Tully_2016}. 
This distance is consistent with the Hubble-flow distance of $45.86\pm1.93$ Mpc inferred from $z=0.009792$ (after correcting for peculiar velocity), assuming a $H_0=73\pm3$ km s$^{-1}$ Mpc$^{-1}$ \citep{Spergel_2007}, within the uncertainties. 
We therefore adopt the distance $D=45.3_{-10.0}^{+12.8}$ Mpc throughout the following analysis.


\subsection{Extinction}
To accurately constrain the properties of SN\,2025cfc, it is essential to estimate its total line-of-sight extinction. 
The Galactic extinction is $A_V^\mathrm{MW}=0.106$ mag according to the dust-map of \cite{Schlafly_2011}. 
We use the `colour method' to estimate the host extinction \citep{2010ApJ...715..833O}. This method assumes that all SNe~IIP have the same photospheric temperature at the end of the plateau phase ($t_\mathrm{PT}-30$ d), and that color differences are primarily due to host galaxy dust extinction. The calculation formula is as follows:
\begin{align}
    &A_V(V-I) = 2.518 \left[ (V - I) - 0.656 \right], \\
    &\sigma(A_V) = 2.518 \sqrt{ \sigma_{(V-I)}^2 + 0.053^2 + 0.059^2 }.
\end{align}
We estimated the $(V - I)$ colours (corrected for Galactic extinction) at the end of the plateau phase and obtained a result of $A_V^\mathrm{host}= 0.020\pm0.208$ mag, close to zero.  
In addition, no Na\,\textsc{I}\,D lines are detected, suggesting that the host-galaxy extinction is negligible. 
Furthermore, comparing the color evolution of SN\,2025cfc, corrected for Galactic extinction, with those of well-studied SNe (see Figure~\ref{color_evolution}), we find that they are almost consistent, also suggesting very small host-galaxy extinction. 
Therefore, we adopt a total extinction of $A_V^\mathrm{total}= 0.106$ mag throughout the following analysis. 

\begin{table}[ht]
\caption {Properties of SN\,2025cfc}
\label{Basic_information} 
\centering
\renewcommand{\arraystretch}{1.4}
\addtolength{\tabcolsep}{0pt}
\begin{tabular*}{\columnwidth}{@{\extracolsep{\fill}} l l l l l @{}}
\hline\hline             
\textbf{Parameters} & \textbf{Value}\\         
\hline                      
R.A. (J2000) & $10^\mathrm{h}29^\mathrm{m}47^\mathrm{s}.522$ \\
Dec. (J2000) & $13^\mathrm{\circ}00^\mathrm{'}53^\mathrm{''}.66$ \\
Discovery date (MJD) & 60726.91 \\
Discovery Mag & 17.75 (L-GOTO) \\
Explosion date (MJD) & $60725.55\pm0.95$ \\
Host Galaxy & UGC\,5695\\
Redshift ($z$) & $0.009792\pm0.0000132^{a}$ \\
Distance & $45.3_{-10.0}^{+12.8}$ $^{b}$ Mpc\\
Distance modulus & $33.28\pm0.54^{b}$ mag \\
$A_V^\mathrm{total}$ & $0.106$ mag\\
Peak magnitude ($V_\mathrm{max}$) & $-17.23\pm0.54$ mag\\
\hline
\end{tabular*}
\vspace{5pt}

\raggedright \footnotesize \rmfamily $^{a}$ NASA/IPAC Extragalactic Database (NED)


\raggedright \footnotesize \rmfamily $^{b}$ \cite{Tully_2016}

\end{table}

\subsection{Explosion epoch}


The last non-detection of SN\,2025cfc in the \textit{o} band was on MJD = 60724.6 with a limiting magnitude of $o > 21.20$ mag, followed by a clear detection on MJD = 60726.5 in the \textit{o} band. We therefore adopt the explosion epoch as the midpoint of these two epochs, MJD = 60725.55 $\pm$ 0.95. Unless otherwise noted, all epochs in this paper are given relative to the explosion date. 
Table~\ref{Basic_information} lists basic information and parameters of SN\,2025cfc adopted in this work.

\section{Photometric Analysis} \label{photo}

\subsection{Multiband light curves}

\begin{figure*}[ht]
    \centering
        \resizebox{17.5cm}{10.5cm} 
    {\includegraphics {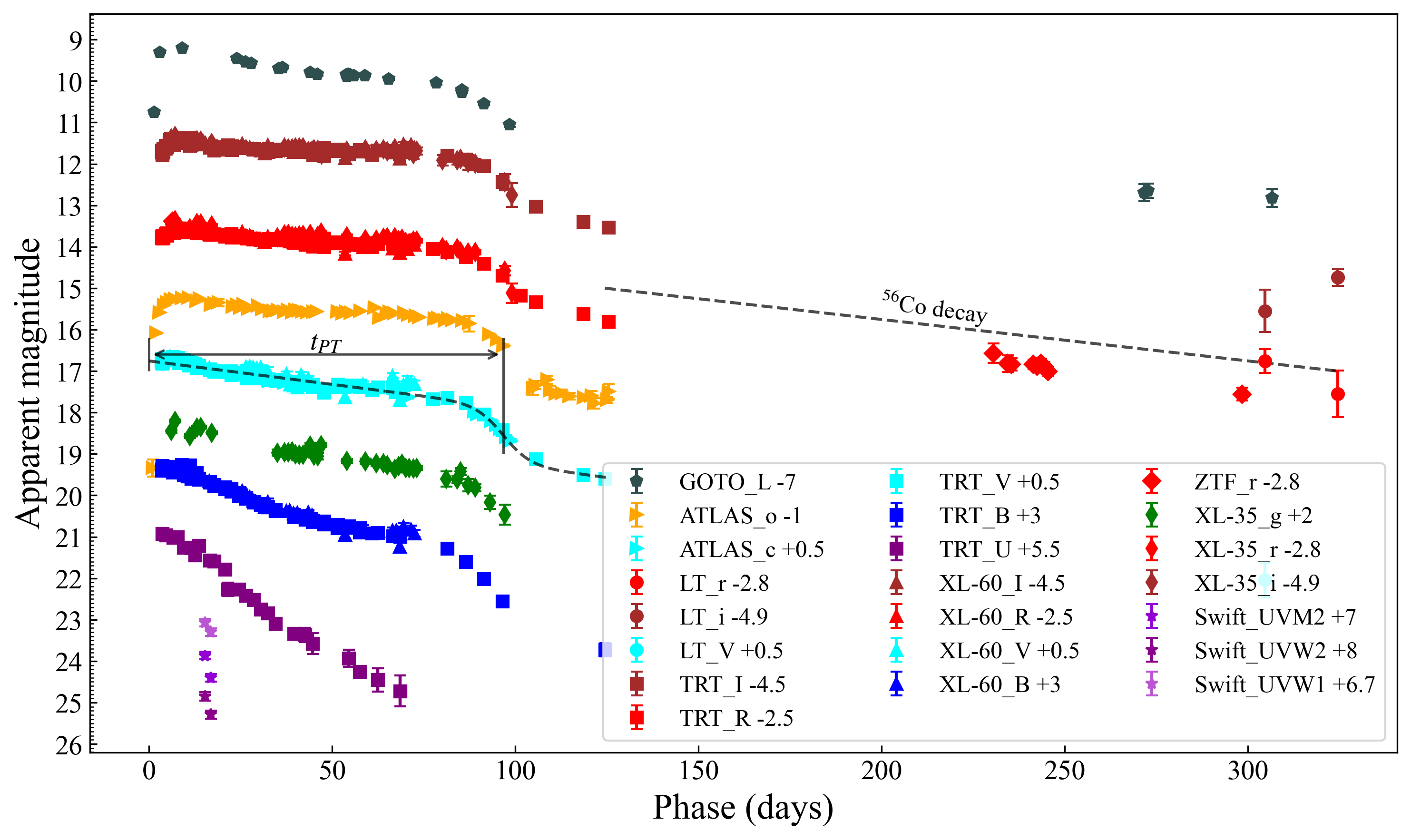}}
        \caption{The multi-band light curves of SN\,2025cfc. The phase represents days relative to the date of explosion, $t_0=60725.55$ MJD.}
        \label{multiband_lc}
\end{figure*}

The multiband light curves are shown in Figure~\ref{multiband_lc}. The \textit{U-}, \textit{UV-} band light curves decline sharply, indicating rapid cooling during the early phase. The \textit{B-, g-, V/c-} band light curves show a less steep decline. Meanwhile, the \textit{I/i-, R/r-, o-} band light curves exhibit a more obvious plateau of $\sim90$ days. 
After the plateau phase, the magnitudes drop sharply in all bands and then maintain a roughly constant decline rate during the tail phase.

\begin{figure*}[ht]
    \centering
    \includegraphics[width=\textwidth]{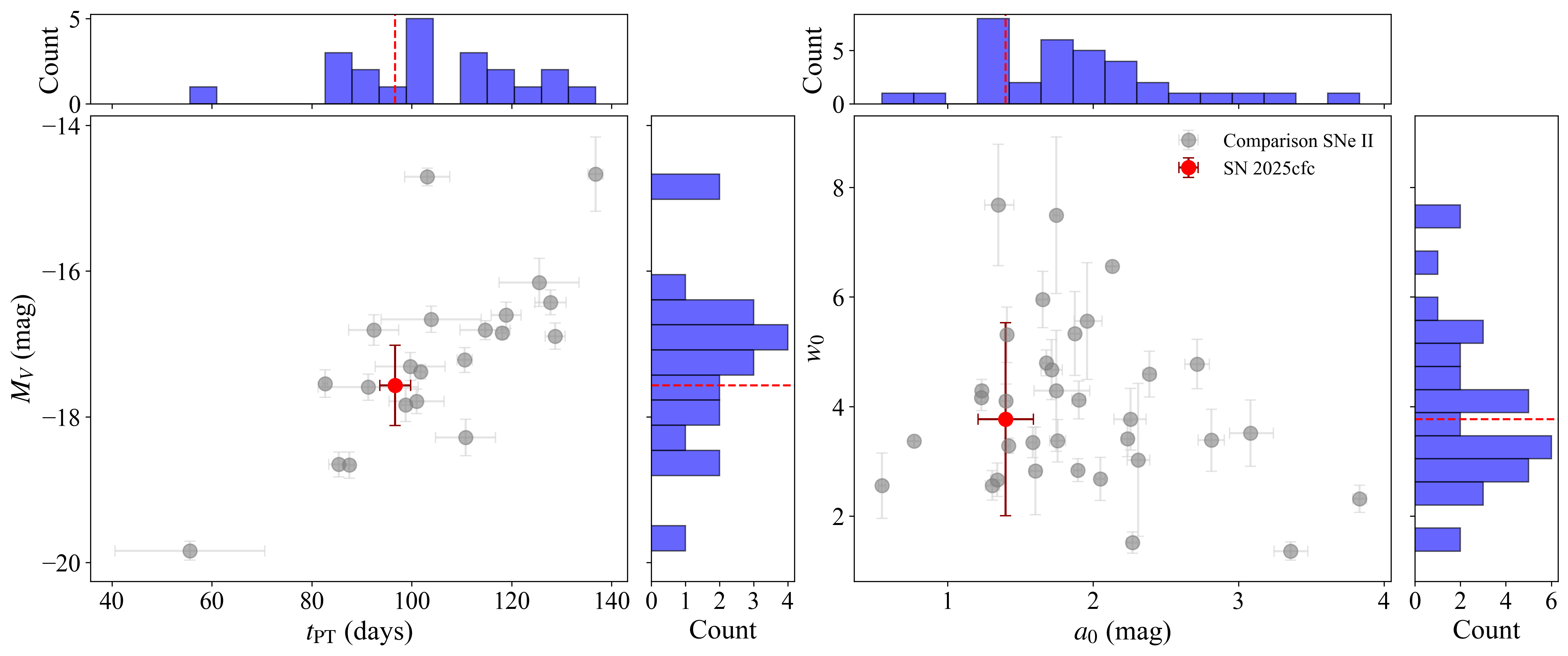}
        \caption{\textit{Left: }Plot of absolute peak magnitude in $V-$band and the plateau length ($t_\mathrm{PT}$). 
        \textit{Right: } Plot of the depth of drop from plateau to tail phase ($a_0$) and the drop slope ($w_0$). 
        The sample of SNe from \cite{Valenti_2016} is marked in grey and SN\,2025cfc is marked in red.}
        \label{compare_lc}
\end{figure*}

The peak absolute magnitude of the $V-$band is $M_V=-17.23 \pm 0.54$\,mag.
We fit the \textit{V}-band light curve with the following formula \citep{Valenti_2016}:
\begin{equation}
    y(t)=\frac{-a_0}{1+e^{(t-t_\text{PT})/w_0}}+(p_0\times t)+m_0
\end{equation}
where $t$ is the days relative to the date of explosion ($t_0=60725.55$ MJD); 
$t_{\mathrm{PT}}$ is the time from the explosion to the mid-point between the plateau magnitude and that of the onset of the tail phase;
$a_0$ represents the drop in magnitudes from the plateau to the radioactive tail and $w_0$ describes how steep this drop is; 
$p_0$ characterizes the slope of the plateau phase and the tail phase, and $m_0$ is a constant. 
The fit to the $V-$band light curve of SN\,2025cfc yields $a_0=1.40\pm0.19$ mag, $p_0=0.0113\pm0.0006$, $w_0=3.77 \pm 1.76$ and $t_\mathrm{PT}=96.70 \pm 3.07$ days.
Figure~\ref{compare_lc} compares these parameters of SN\,2025cfc with those of the SNe~IIP sample from \cite{Valenti_2016}. It can be seen that SN\,2025cfc is a typical SN~IIP, as all four parameters fall within the 1 $\sigma$ range of the sample distributions.

\subsection{Colour curves}
\begin{figure}[ht]
    \centering
    \includegraphics[width=\hsize]{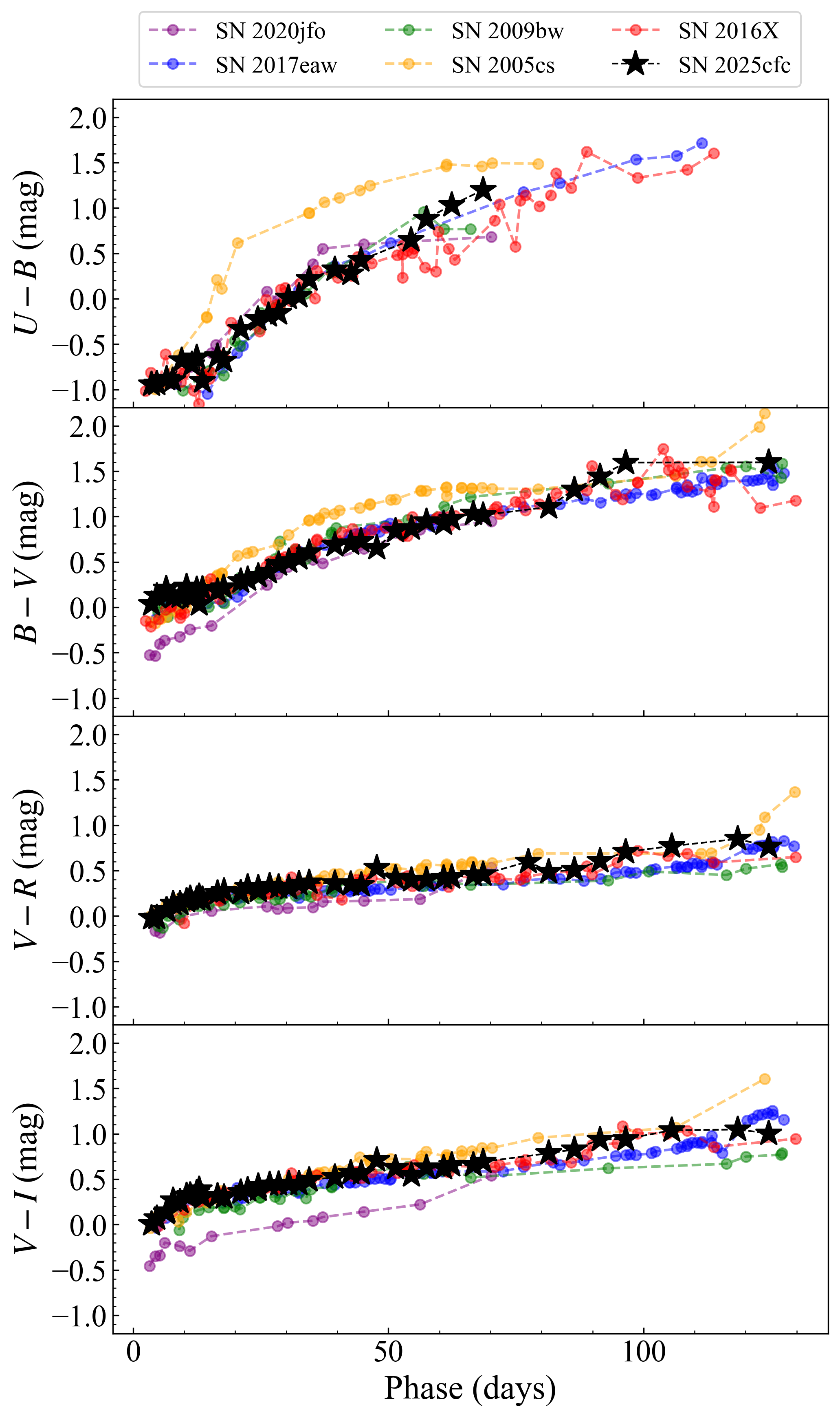}
        \caption{
            The color evolution of SN\,2025cfc compared with other SNe~IIP. 
            SN 2020jfo: \cite{SN2020jfo_Teja_2022}; 
            SN 2017eaw: \cite{SN2017eaw_Tsvetkov_2018}; 
            SN 2009bw: \cite{SN2009bw_Inserra_2012}; 
            SN 2005cs: \cite{Pastorello_2009_sn2005cs}; 
            SN 2016X: \cite{SN2016X_Huang_2018}}
        \label{color_evolution}
\end{figure}

The reddening-corrected color evolution is shown in Figure~\ref{color_evolution}, compared with other well-studied Type II SNe. 
The overall evolution is similar to that of typical Type II SNe. 
In the first $\sim$50 days after explosion, the $U-B$ and $B - V$ colours gradually redden by $\gtrsim1.0$ mag and $\gtrsim0.5$ mag, respectively, which is attributed to the expansion and cooling of the ejecta, while the $V - R$ and $V - I$ colours evolve more slowly. 
During the subsequent plateau phase, the colours evolve at a much slower rate, indicating a nearly constant effective temperature throughout this period. 
After the plateau, the color continues to redden.

\subsection{Bolometric light curve}

We estimate the bolometric light curve, the evolution of the blackbody temperature and radius using the SuperBol package \citep{superbol}. 
We constructed the pseudo-bolometric light curve from ultraviolet-optical photometry. The light curve in each band was interpolated to the temporal sampling of the reference band and, where necessary, extrapolated assuming constant colours or polynomial. 
At wavelengths outside the observed filter coverage, the flux was simply set to zero. 
We also estimated the bolometric luminosity by fitting a blackbody to the multi-band Spectral Energy Distribution (SED) at each epoch. The bolometric light curve includes the observed flux integral plus blackbody corrections for flux outside the observed filter coverage in the UV and NIR, with the UV contribution attenuated to account for line blanketing. 

\begin{figure}[ht]
    \centering
    \includegraphics[width=\columnwidth]{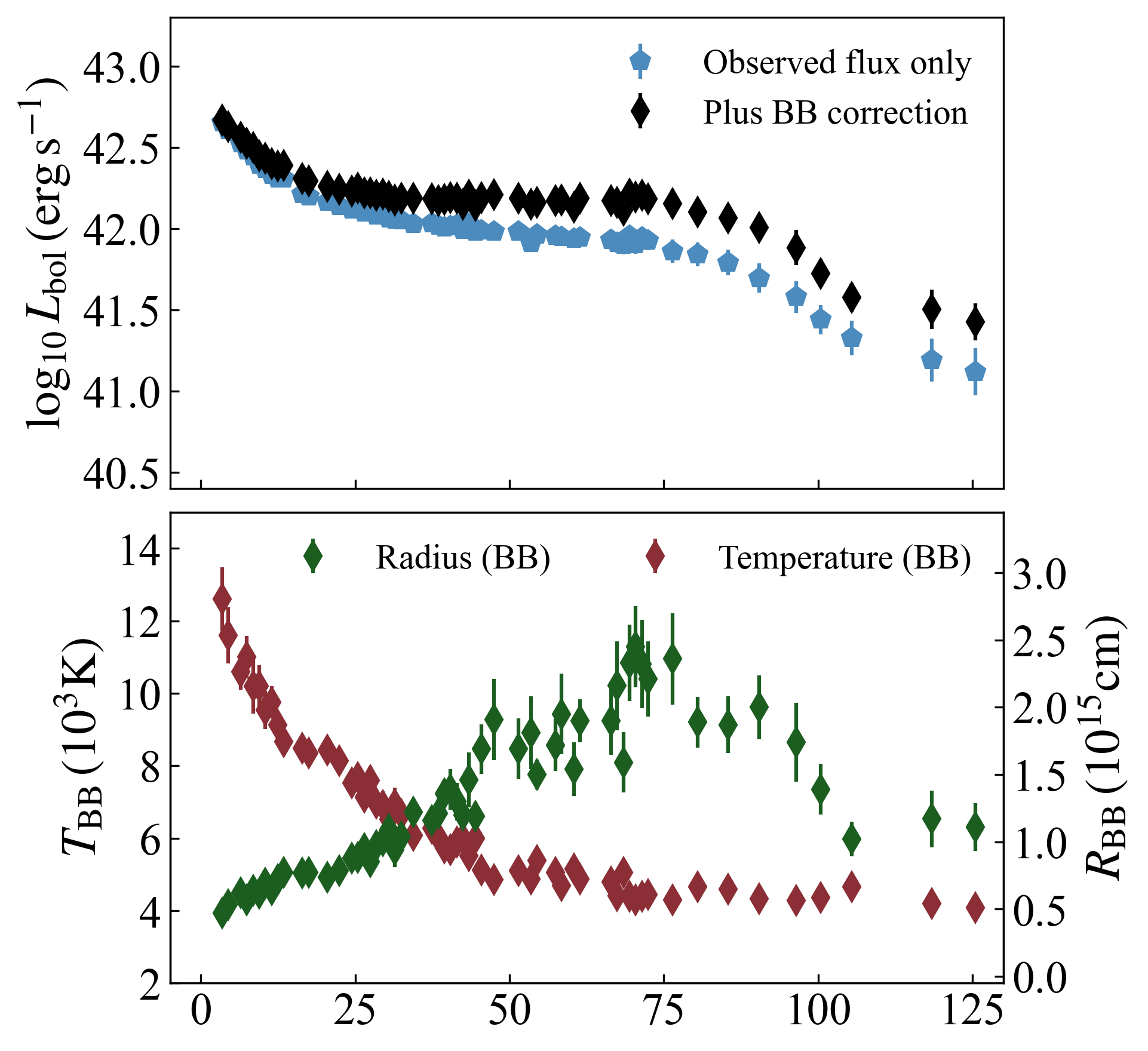}
        \caption{
            \textit{Top: }Logarithmic bolometric luminosity ($L_{\mathrm{bol}}$). 
            \textit{Bottom: }Evolution of the blackbody temperature ($T_{\mathrm{BB}}$) and radius ($R_{\mathrm{BB}}$). 
            The phase represents days relative to the date of explosion, $t_0=60725.55$ MJD.}
        \label{bolometric_lc}
\end{figure}

The bolometric evolution of SN\,2025cfc is shown in Figure~\ref{bolometric_lc}. 
At early times, the blackbody-corrected luminosity reaches an initial peak of $\sim4.0\times10^{42}$ erg s$^{-1}$, with a temperature of $\sim1.3\times10^4$ K and a photospheric radius of $4.7\times10^{14}$ cm. 
Over the next $\sim35$ days, the luminosity decreases to $\sim1.39\times10^{42}$ erg s$^{-1}$, the temperature falls to $\sim6.0\times10^3$ K, and the radius expands to $\sim1.2\times10^{15}$ cm. 
During the plateau phase, the luminosity, temperature and radius change slowly. 
Following the plateau, the luminosity declines to $\sim2.5\times10^{41}$ erg s$^{-1}$, the temperature drops to $\sim4.1\times10^3$ K, and the radius shrinks to $\sim1.1\times10^{15}$ cm.

\section{Spectroscopic Analysis} \label{spec}



\begin{figure*}
    \sidecaption
    {\includegraphics[width=12cm]{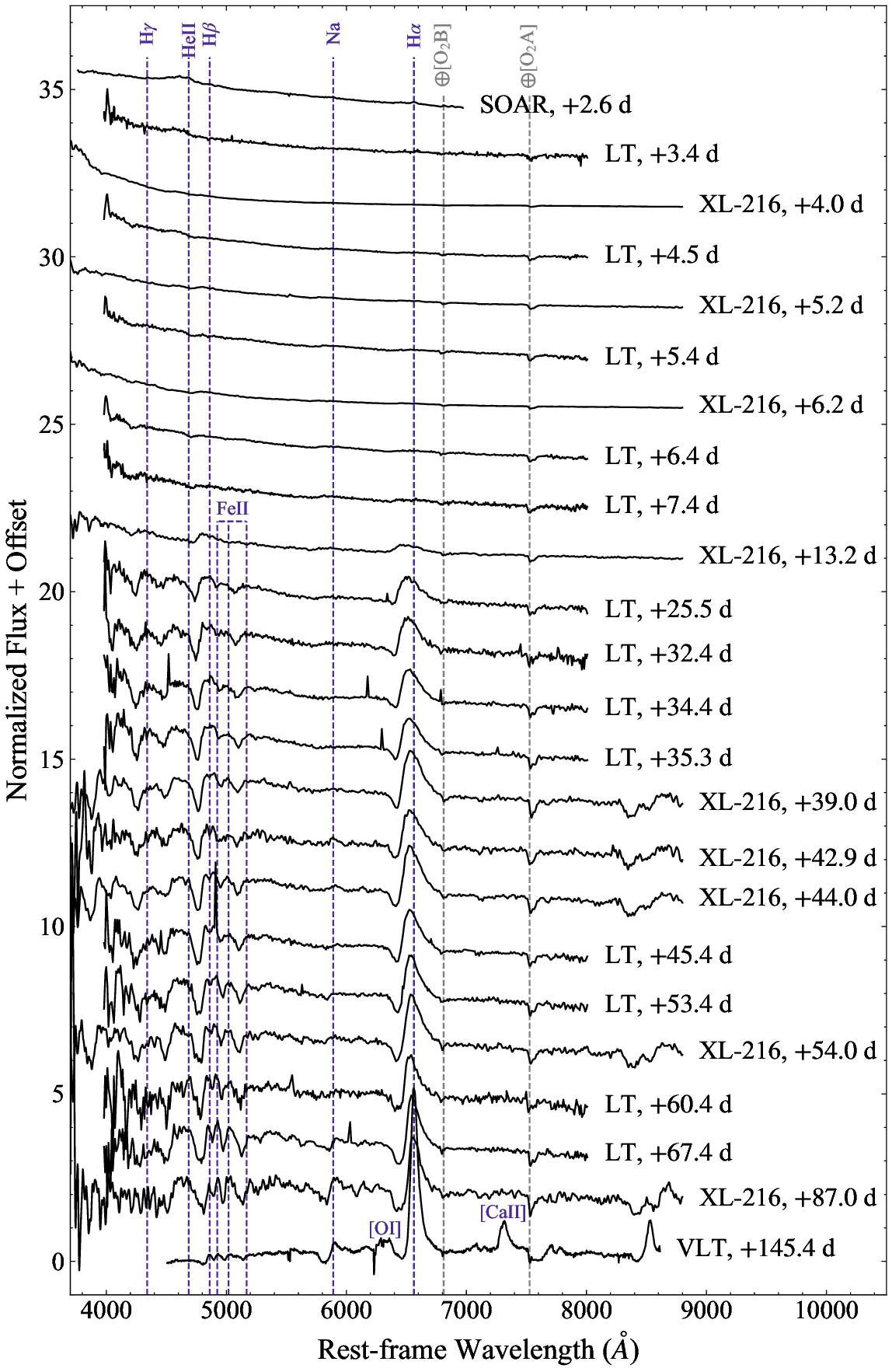}}
        \caption{Spectroscopic evolution of SN\,2025cfc. 
        The spectra are shown in the rest frame. The phase represents days relative to the date of explosion, $t_0=60725.55$ MJD.}
        \label{spectra}
\end{figure*}

The optical spectra of SN\,2025cfc, obtained from $t=2.6$ days to $t=145.4$ days, are presented in Figure~\ref{spectra}. 
The early-phase spectra are dominated by a blue continuum. 
\cite{flash_features_of_SN2025cfc} reported a broad, blueshifted feature near He\,\textsc{ii}\,$\uplambda4686$ in the earliest spectrum ($+2.6$\,d), which may be associated with flash ionization, possibly blending N\,\textsc{iii}\,$\uplambda\uplambda$4634, 4641, and He\,\textsc{ii}\,$\uplambda4686$. This feature is also visible in the $+3.4$\,d spectrum obtained with the LT. These high-ionization features provide strong evidence for the presence of CSM \citep{GalYam_2014}.
Weak, shallow P-Cygni profiles of the Balmer lines appear at about 5 days after explosion. 
As the ejecta expands and cools, the continuum becomes redder, and the H$\alpha$, H$\beta$ and H$\gamma$ lines become deeper and more prominent. 
From $t=13.2$ days, Fe\,\textsc{ii}\,$\uplambda\uplambda$4924, 5018, 5169 start to appear, followed by the Na line. 
During the nebular phase, the decay of $^{56}$Co to $^{56}$Fe dominates the energy input. Meanwhile, as the ejecta become optically thin, the P-Cygni absorption features fade away. 
At the same time, [Ca\,\textsc{ii}]\,$\uplambda\uplambda$7291, 7324 and [O\,\textsc{i}]\,$\uplambda\uplambda$6300, 6364 lines emerge. 
H$\alpha$ remains exceptionally prominent throughout the entire evolution. 



\subsection{Line velocity evolution}

\begin{figure}[ht]
    \centering
    \includegraphics[width=\hsize]{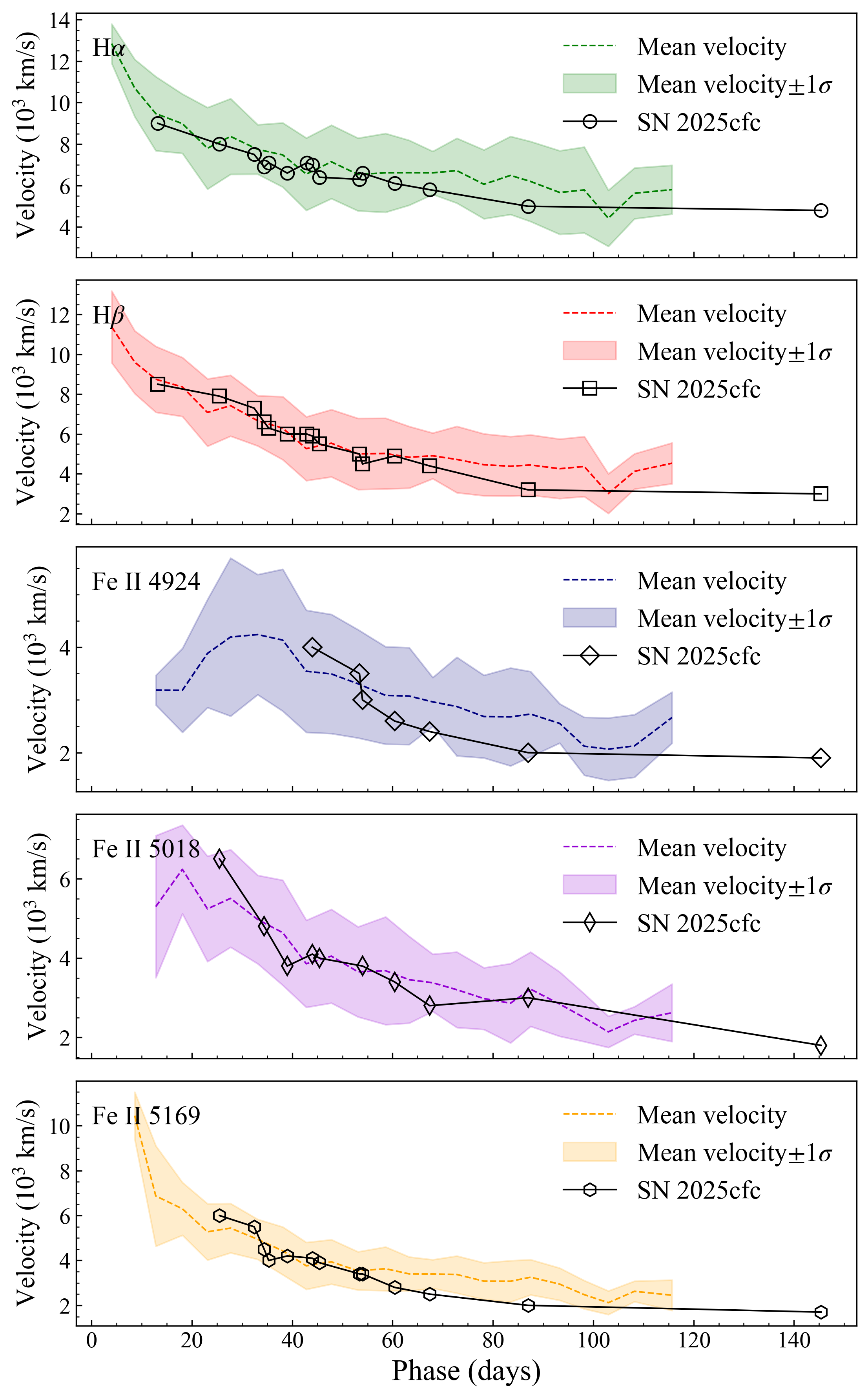}
        \caption{
            Line velocity evolution of SN\,2025cfc. The velocities are estimated from the absorption minima. The velocities are compared with the sample of \cite{Gutierrez_2017}, where the black solid lines are the observed velocities, the dashed lines are the mean velocities, and the shaded areas represent the $1\sigma$ scatter about the mean.}
        \label{velocity}
\end{figure}

The velocities of H$\alpha$, H$\beta$, and Fe\,\textsc{ii}\,$\uplambda\uplambda$4924, 5018, 5169, shown in Figure~\ref{velocity}, are estimated from the positions of their absorption minima. 
All five lines exhibit a decline in velocity over time, reflecting the recession of the photosphere as the ejecta expand. 
The H$\alpha$ and H$\beta$ velocities decline from $\sim$9000 and $\sim$8500 km s$^{-1}$ at $t=13.2$ days to $\sim$4800 and $\sim$3000 km s$^{-1}$ at $t=145.4$ days, respectively. 
The Fe\,\textsc{ii} lines show a similar decline: Fe\,\textsc{ii}\,$\lambda$4924 falls from $\sim$4000 km s$^{-1}$ at $t=44.0$ days to $\sim$1900 km s$^{-1}$ at $t=145.4$ days, while Fe\,\textsc{ii}\,$\lambda$5018 and $\lambda$5169 fall from $\sim$6500 and $\sim$6000 km s$^{-1}$ at $t=25.5$ days to $\sim$1800 and $\sim$1700 km s$^{-1}$ at $t=145.4$ days, respectively. 
The evolution of line velocity is consistent with the sample from \cite{Gutierrez_2017} within the uncertainties, indicating a normal explosion energy.

\subsection{Nebular spectrum}

\begin{figure*}[ht]
    \sidecaption
    \includegraphics[width=12cm]{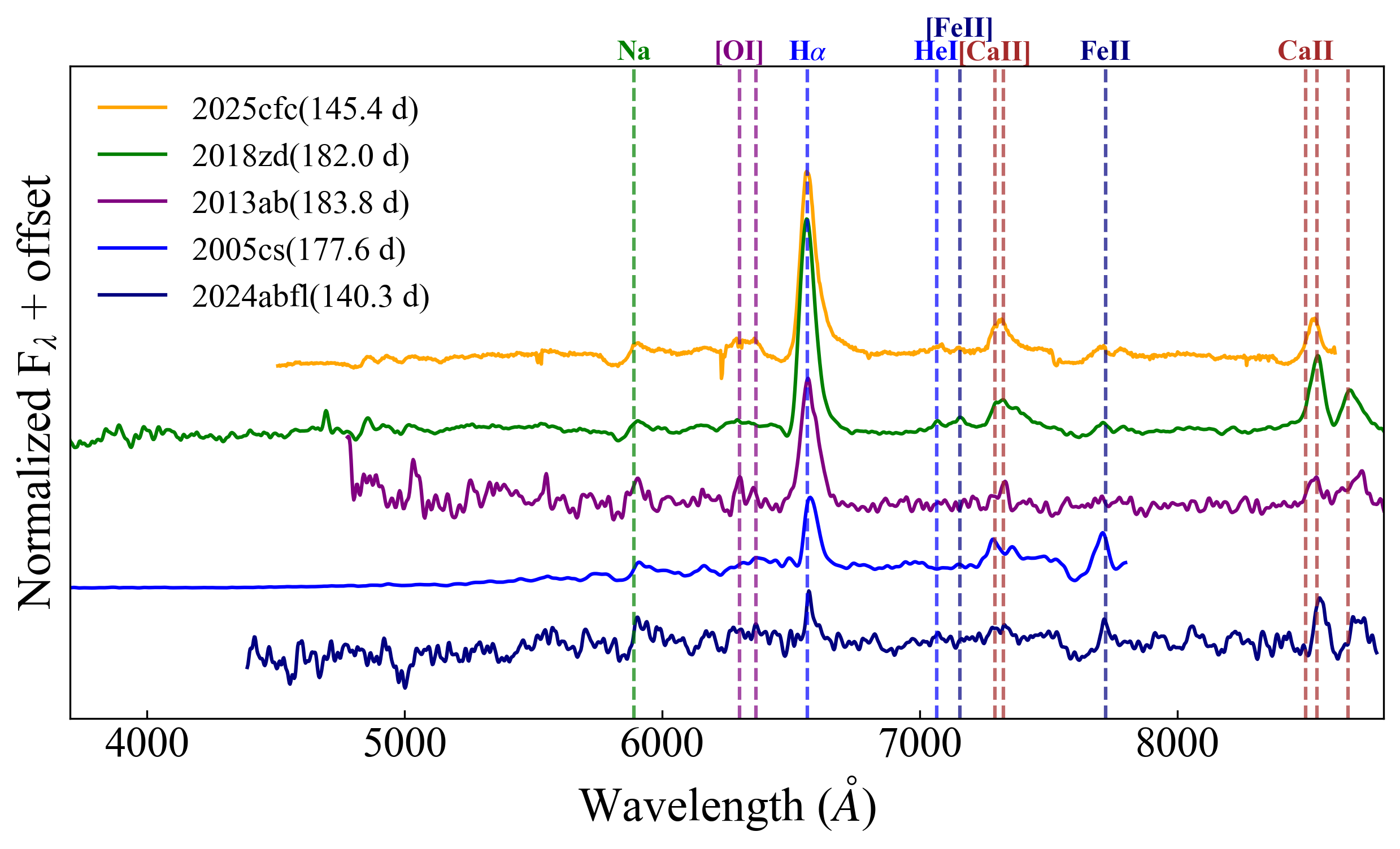}
        \caption{Nebular spectrum of SN\,2025cfc at 145.4 days postexplosion compared with the nebular spectra of SN\,2018zd \citep{Zhang_2020_sn2018zd}, SN\,2013ab \citep{Bose_2015_sn2013ab}, SN\,2005cs \citep{Pastorello_2009_sn2005cs} and SN\,2024abfl \citep{xiaohan_sn2024abfl}. 
        }
        \label{nebular_spectra}
\end{figure*}

We obtained a nebular spectrum of SN\,2025cfc at 145.4 days postexplosion. The nebular spectrum of SN\,2025cfc is similar to that of other SNe\,II presented in Figure~\ref{nebular_spectra}, which is characterized by prominent H$\alpha$ emission line, as well as Na\,\textsc{i}\,D and the Ca\,II\,NIR triplet. The [Ca\,II]\,$\uplambda\uplambda$7291, 7324 and [O\,I]\,$\uplambda\uplambda$6300, 6364 doublets are both clearly detected. 

\begin{figure*}
    \sidecaption
    \includegraphics[width=12cm]{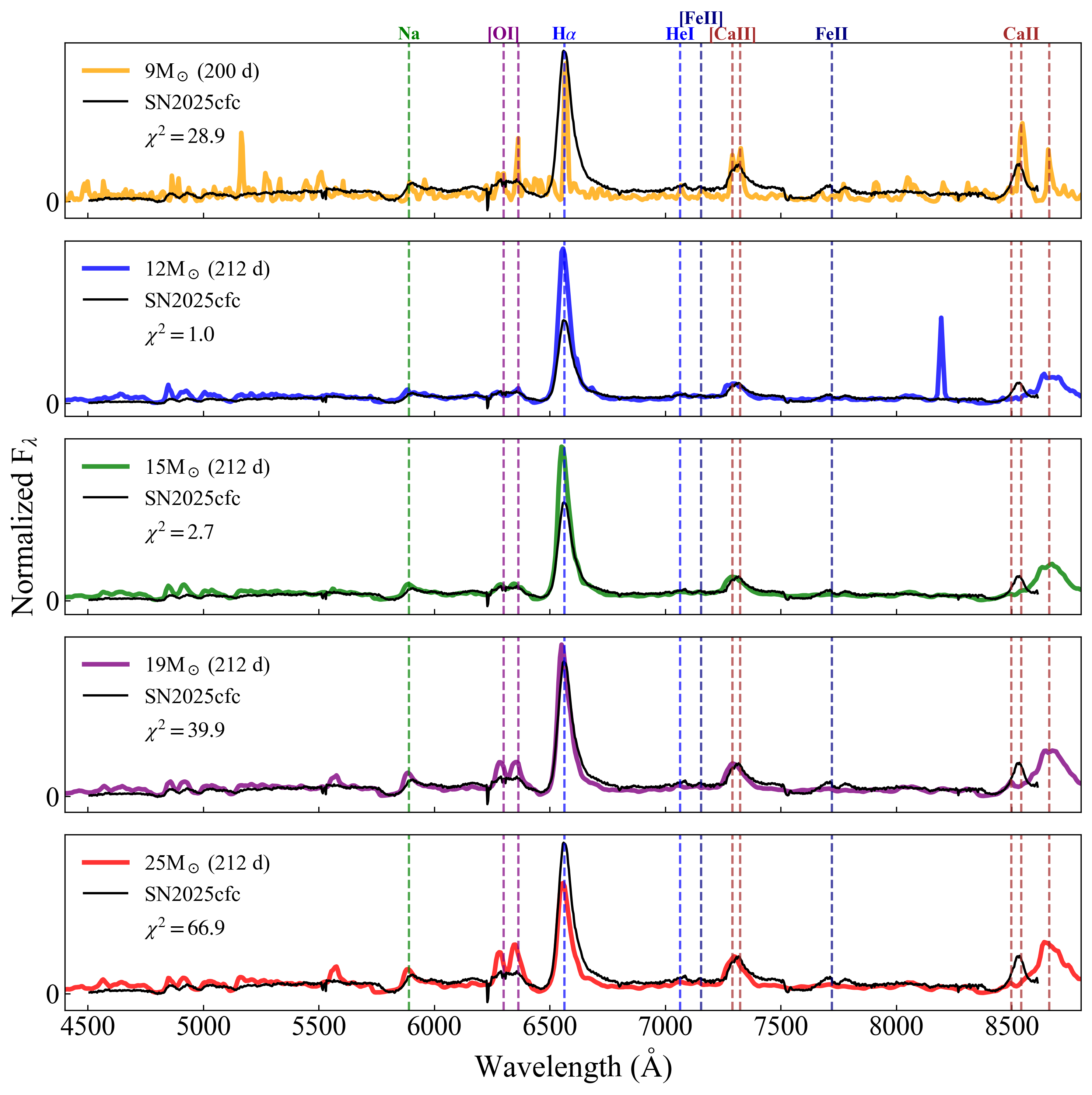}
        \caption{Nebular spectrum of SN\,2025cfc at 145.4 days post-explosion compared with the 9 $M_\odot$, 12 $M_\odot$, 15 $M_\odot$, 19 $M_\odot$ and 25 $M_\odot$ models of \cite{Jerkstrand_2014,Jerkstrand_2018}. $\chi^2$ quantifies the discrepancy between the observed and modeled spectra near the [O\,I] 6300, 6364\,\AA\ emission lines.
        }
        \label{Jerkstrand_continue}
\end{figure*}

The [O\,I]\,$\uplambda\uplambda$6300, 6364 doublets can be used to infer the progenitor mass because these lines arise mainly from oxygen synthesized in the core during the explosion, and the amount of synthesized oxygen increases strongly with the progenitor ZAMS mass \citep{Woosley_1995,Jerkstrand_2012}. 
\cite{Jerkstrand_2012,Jerkstrand_2014} also showed that the [O\,I]\,$\uplambda\uplambda$6300, 6364 doublets is highly sensitive to the ZAMS mass, whereas the [Ca\,II]\,$\uplambda\uplambda$7291, 7324 doublets is much less sensitive. Therefore, we scaled our spectrum to the model [Ca\,II]\,$\uplambda\uplambda$7291, 7324 doublets flux, and compared the [O\,I]\,$\uplambda\uplambda$6300, 6364 doublets with that of the models from \citet{Jerkstrand_2014,Jerkstrand_2018}. 
As shown in Figure~\ref{Jerkstrand_continue}, our observed spectrum is broadly consistent with the $M_\mathrm{ZAMS}=12$ and $15\,M_\odot$ models, whereas the $9$ and $19\,M_\odot$ models are less consistent with the observations. This suggests that the progenitor mass lies between $9$ and $19\,M_\odot$.

\section{Radiation-hydrodynamic modelling} \label{model}

\subsection{The progenitor mass and explosion properties}



We estimate the $^{56}$Ni mass from the tail blackbody-corrected luminosity $L_\mathrm{bol}$ \citep{Hamuy_2003}:
\begin{equation}
    M_{Ni}=7.866\times10^{-44}\times L_\mathrm{t}\exp{\frac{(t-t_0)/(1+z)-6.1}{111.26}}M_\odot
\end{equation}
where $z$ is the redshift and $t_0$ is the explosion time. 
The tail luminosity of SN\,2025cfc, $L_t = 2.47\times10^{41}$ erg s$^{-1}$, measured at $t=125.45$ days, implies a $^{56}$Ni mass of $0.06\pm0.01$ $M_\odot$. 
We also estimate the $^{56}$Ni mass using the nickel-magnitude-stepness (NMS) relation for the \textit{VRI} bands \citep{Rodriguez_2021}: 
\begin{align}
    &\log M_{^{56}\mathrm{Ni}}=a_x+b_xM_x^{\mathrm{50d}}+c_x\log S_x,\\
    &S_x=\biggl(\frac{a_{0,x}}{4w_{0,x}}+\frac{p_{0,x}}{100 \mathrm{d}}\biggr)/(1+z),
\end{align}
where $M_x^{\mathrm{50d}}$ is the $x-$band absolute magnitude at $t=50$ d and $S_x$ is the $x-$band steepness ($x=V$, $R$ or $I$). 
$a_x$, $b_x$, and $c_x$ are the coefficients (see Table~8 of \citet{Rodriguez_2021}). $a_{0,x}$, $w_{0,x}$, and $p_{0,x}$ are estimated using the formula of \cite{Valenti_2016} (see their Equation~(1)). 
Using absolute magnitudes of $-16.54$, $-16.96$, and $-17.17$ in the $V$, $R$, and $I$ bands, respectively, this relation yields $^{56}$Ni masses of 0.04, 0.05 and 0.04 $M_\odot$ for the \textit{V}, \textit{R}, and \textit{I} bands. These values are consistent, within the uncertainties, with the $^{56}$Ni mass estimated from the tail blackbody-corrected luminosity. 
We therefore adopt the mean value of $M_\mathrm{Ni}=0.05\pm0.01$ $M_\odot$ throughout this paper.

\begin{figure}[ht]
    \centering
    \includegraphics[width=\columnwidth]{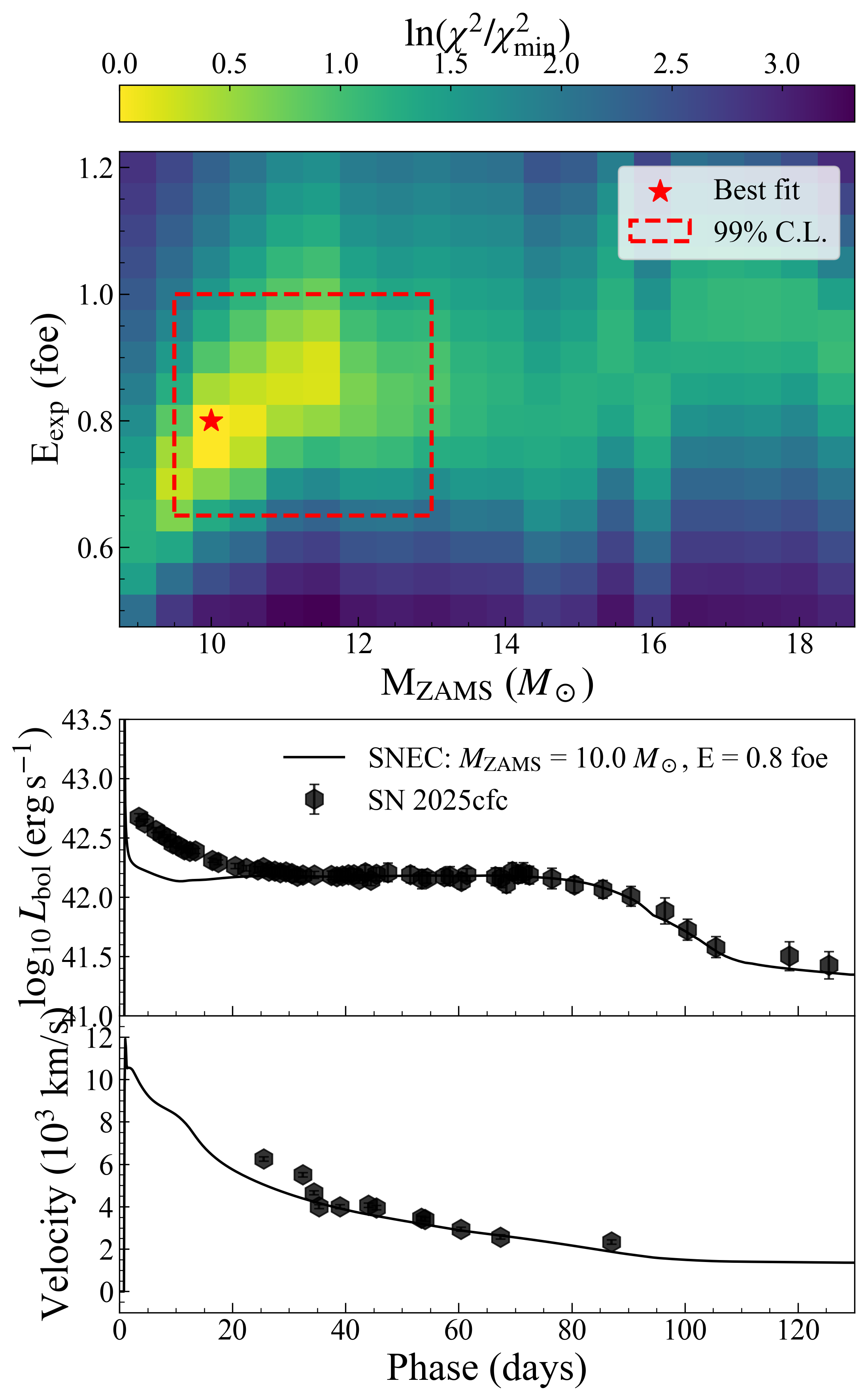}
        \caption{
            \textit{Top: }The heat map of the SuperSNEC models compared to the data. 
            \textit{Bottom: }The best fitting light curve of the models, together with the corresponding model-derived temperature and velocity compared with our data. The velocities are estimated from the mean value of the Fe\,\textsc{ii} lines.
            The phase represents days relative to the date of explosion, $t_0=60725.55$ MJD.}
        \label{SuperSNEC}
\end{figure}

To estimate the progenitor mass ($M_\mathrm{ZAMS}$) and explosion energy ($E_\mathrm{exp}$), we fit the blackbody-corrected bolometric light curve to a grid of \texttt{SuperSNEC} models \citep{SuperSNEC}, an accelerated version of the SuperNova Explosion Code \citep[\texttt{SNEC},][]{SNEC}. 
The progenitor models were calculated by the \texttt{KEPLER} code \citep{Sukhbold_2016}. 
We exclude the first 35 days of the light curve, as this period may be affected by CSM interaction (see Section~\ref{csm_interaction}). 
Given the distance uncertainty, we include a scaling factor in our light-cuve fitting. 
The best-fitting values are $M_\mathrm{ZAMS}=10.0_{-0.5}^{+3.0}$ $M_\odot$ and $E_\mathrm{exp}=0.8_{-0.15}^{+0.20}$ foe (1 foe = $10^{51}$ erg), as shown in Figure~\ref{SuperSNEC}. 
It is worth noting that the uncertainties in extinction and explosion time were not included in the fitting.

We also estimate the progenitor mass and explosion properties using the scaling relations of \cite{Sukhbold_2016}:
\begin{align}
    L_{50}&=1.85\times10^{42}E_{51}^{5/6}M_{10}^{-1/2}R_{0,500}^{2/3}\,\mathrm{erg\,s}^{-1}\\
    t_\mathrm{p,0}&=88E_{51}^{-1/6}M_{10}^{1/2}R_{0,500}^{1/6}\,\mathrm{days}\\
    t_\mathrm{PT}&=t_\mathrm{p,0}\times\biggl(1+C_\mathrm{f}M_\mathrm{Ni}E_{51}^{-1/2}M_{10}^{-1/2}R_{0,500}^{-1}\biggr)^{1/6}
\end{align}
where $L_{50}$ is the bolometric luminosity at $t=50$ days, $t_\mathrm{PT}$ is the plateau length, $E_{51}$ is the final kinetic energy of the explosion in foe units, $R_{0,500}$ is the progenitor radius in units of 500 $R_\odot$, and $M_{10}$ is the mass of progenitor hydrogen envelope in units of 10 $M_\odot$. 
Following \cite{Tinyanont_2022}, we use the values in Table~2 of \cite{Sukhbold_2016} to break the degeneracy between the hydrogen envelope mass and the progenitor radius, as both are monotonic for $M_{\mathrm{ZAMS}} < 20~M_\odot$. 
The luminosity of SN\,2025cfc at $t=50$ days, $L_{50}=(1.4\pm0.5)\times10^{42}$ erg s$^{-1}$, yields an explosion energy of $E_\mathrm{exp}=0.6_{-0.5}^{+0.5}$ foe, a ZAMS mass of $M_\mathrm{ZAMS}=9.3_{-1.2}^{+10.9}$ $M_\odot$, a progenitor radius of $R_0=410_{-9}^{+630}$ $R_\odot$ and a hydrogen-envelope mass of $M_\mathrm{env}=7.2_{-0.1}^{+2.1}$ $M_\odot$, at the 99\% confidence level. 
The results of explosion energy and progenitor mass are consistent with the values derived from the SuperSNEC models within uncertainties.

\subsection{CSM interaction} \label{csm_interaction}

The light curve of SN\,2025cfc exhibits significant excess flux at $\lesssim35$ days compared with the bare RSG models. Together with the early flash-ionization features, this suggests that CSM interaction may contribute to the early luminosity.
To account for the early excess flux, we add CSM components attached to the RSG surface with varying outer radii $R_\mathrm{ext}$ and density to the 10.0 $M_\odot$ progenitors (best-fitting model to the $\gtrsim35$ days light curve), explode them with an explosion energy of 0.8 foe using \texttt{SuperSNEC}, and fit the bolometric light curve of SN\,2025cfc to these models. 
We adopt the same assumptions as \cite{Morozova_2018} for the CSM, namely a steady-state wind with constant temperature and composition equal to the surface values of the underlying RSG models:
\begin{align}
    \rho(r)&=\frac{\dot{M}}{4\pi r^2v_\mathrm{wind}}=\frac{K}{r^2}\\
    M_\mathrm{CSM}&=\int_{R_\mathrm{RSG}}^{R_\mathrm{ext}}4\pi r^2\rho(r)\mathrm{d}r=4\pi K(R_\mathrm{ext}-R_\mathrm{RSG})
\end{align}
where $M_\mathrm{CSM}$ is the total mass of CSM; $R_\mathrm{ext}$ is the outer radius of CSM; $v_\mathrm{wind}$ is the wind velocity. 
Thus, the properties of the CSM can be described by two parameters, $K$ and $R_\mathrm{ext}$, and the CSM mass can be easily derived from these two parameters.

\begin{figure}[ht]
    \centering
    \includegraphics[width=\columnwidth]{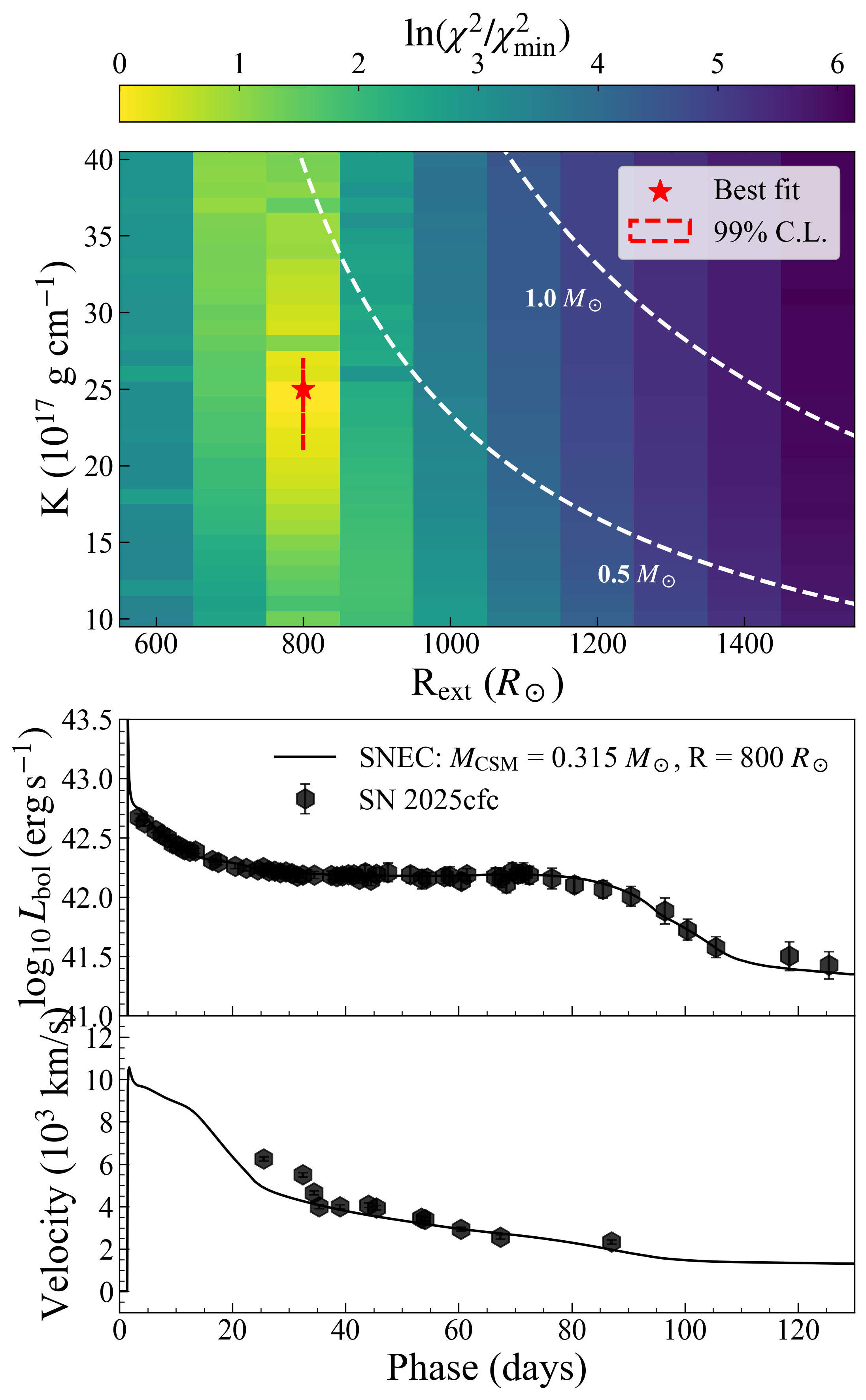}
        \caption{
            Same as Figure~\ref{SuperSNEC}, but with CSM included in the model.
            }
        \label{SuperSNEC_CSM}
\end{figure}

\begin{figure}[ht]
    \centering
    \includegraphics[width=\columnwidth]{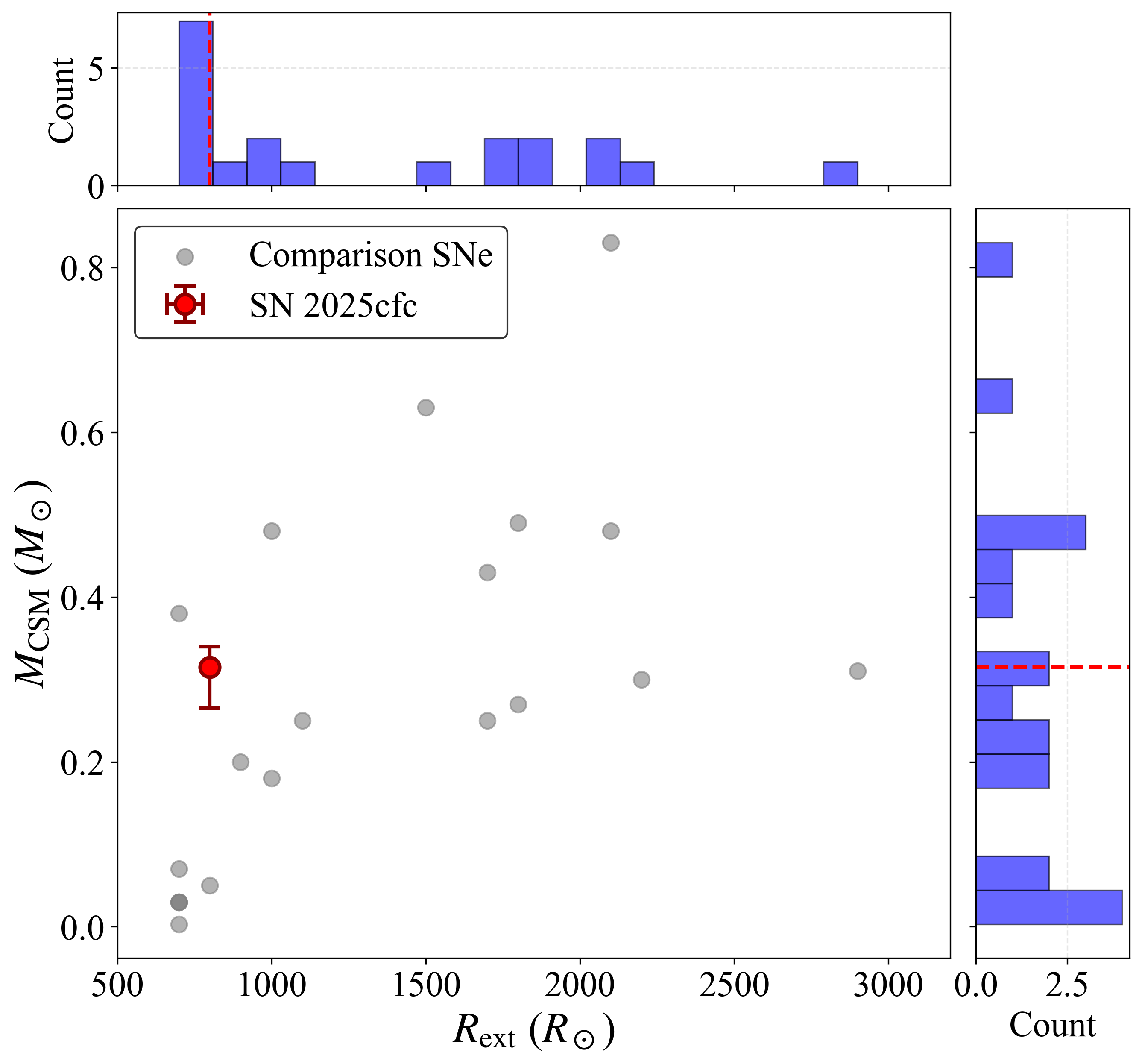}
        \caption{
            Plot of the total mass of CSM ($M_\mathrm{CSM}$) and the extent $R_\mathrm{ext}$. The sample of SNe from \cite{Morozova_2018} is marked in grey and SN\,2025cfc is marked in red.
            }
        \label{CSM_compare}
\end{figure}

As shown in Figure~\ref{SuperSNEC_CSM}, the best-fitting values are $K=(2.5_{-0.4}^{+0.2})\times10^{18}$~g~cm$^{-1}$ and $R_\mathrm{ext}=800_{-0}^{+0}\,R_\odot$, yielding a CSM mass of $M_\mathrm{CSM}=0.315_{-0.05}^{+0.025}\,M_\odot$. 
Compared to the sample from \cite{Morozova_2018} shown in Figure~\ref{CSM_compare}, the inferred $M_\mathrm{CSM}$ and $R_\mathrm{ext}$ are consistent with typical measurements. 


\subsection{Discussion}


Taking $v_\mathrm{wind}=10$ km s$^{-1}$ \citep{Chugai1991}, a progenitor radius of $R_0=513$ $R_\odot$, and an outer CSM radius of $R_\mathrm{ext}\sim800$ $R_\odot$, we derive a duration of the pre-explosion mass loss of $\sim0.63$ year and a mass-loss rate of $\dot{M}\sim0.5$ $M_\odot$ yr$^{-1}$, far higher than the typical mass-loss rates of RSGs \citep{Smith_2016}. 
Such a high mass-loss rate is hard to explain with a standard stellar wind. 
Instead, the dense CSM may indicate increased activity in the RSG during the last one year of its life.



\cite{Morozova_2018} conducted a detailed study of 20 Type II SNe under a steady-state wind assumption, and found that most of them exhibited dense CSM. Adopting a wind speed of $10\sim100$ km s$^{-1}$ results in unusually high mass-loss rates. Therefore, the authors advised against converting the mass and outer radius of the CSM into mass-loss rates because it is hard to estimate the wind speed and can strongly affect the derived mass-loss rate.
In addition, \cite{Moriya_2017} point out that neglecting wind acceleration can severely overestimate the mass-loss rate of the progenitor. 
With a similar CSM mass, the accelerating wind assumption would require a mass-loss rate that is several orders of magnitude lower than that of the steady-state wind assumption. 
\cite{Fuller_2024} also suggest that such extreme mass-loss rates are overestimated. Instead, they provide a new perspective on the origin of the CSM, which suggests that the dense CSM can be explained by the RSG chromosphere. 
\citet{Goldberg_2020} also proposed a non-CSM explanation for the early excess flux, namely pulsations. However, given that 1D models cannot resolve the 3D structure of the outermost envelope, the authors explicitly refrained from making strong claims about whether pulsations alone can explain the early light-curve diversity, so the pulsation explanation for the early light curves remains uncertain. 
Future work should consider alternative assumptions and compare different models to identify their discrepancies.

\section{Summary} \label{sum}



We have presented photometric and spectroscopic observations and an analysis of SN\,2025cfc in this paper.
This is a Type\,IIP\,SNe with a plateau length of $96.7\pm3.07$ days and a peak absolute magnitude of $M_V=-17.57\pm0.55$ mag. 
The early spectra of SN\,2025cfc are characterized by a blue continuum and several broad Balmer P-Cygni profiles. 
Flash-ionization features are also visible in the early spectra, indicating the presence of CSM.
The Balmer P-Cygni profiles become prominent and some metal lines begin to emerge during the plateau phase. The [Ca\,II]\,$\uplambda\uplambda$7291, 7324 and [O\,I]\,$\uplambda\uplambda$6300, 6364 doublets are both observed during the nebular phase. 

We estimate a $^{56}$Ni mass of $0.05\pm0.01$ $M_\odot$ from the tail luminosity and the NMS relation.
The radiation-hydrodynamic modelling yields a progenitor mass of $M_\mathrm{ZAMS}=10.0_{-0.5}^{+3.0}$ $M_\odot$ and an explosion energy of $E_\mathrm{exp}=0.8_{-0.15}^{+0.20}$ foe. 
The nebular spectrum implies a progenitor mass of $9-19$ $M_\odot$, and the scaling relations give $9.3_{-1.2}^{+10.9}$ $M_\odot$. 
These estimates are broadly consistent, and we adopt $10.0_{-0.5}^{+3.0}$ $M_\odot$ as the preferred progenitor mass. 

In addition, the early light curve of SN\,2025cfc exhibits excess flux compared with the bare-RSG models. Together with the early flash-ionization features, this suggests the presence of dense CSM. 
We estimate a CSM mass of $0.315_{-0.05}^{+0.025}$ $M_\odot$, and an outer CSM radius of $\sim800$ $R_\odot$ from the radiation-hydrodynamic modelling. 
Such dense CSM may indicate enhanced mass-loss activity in the final stages of the progenitor's evolution. 

\begin{acknowledgements}
    This work is funded by the Strategic Priority Research Program of the Chinese Academy of Sciences grants No. XDB0550303 (part of No. XDB0550300) and No. XDB0550102 (part of No. XDB0550100), the National Natural Science Foundation of China grant No. 12303051, and the China Manned Space Program No. CMS-CSST-2025-A14.
    WXL is supported by the NSFC (Grant Nos. 12120101003 and 12373010), the National Key R\&D Program of China (Grant Nos. 2022YFA1602902 and 2023YFA1607804), the Strategic Priority Research Program of the Chinese Academy of Sciences (Grant Nos. XDB0550100 and XDB0550000), and the NAOC Programs (Grant Nos. E5ZB7801).
    ZG is supported by FONDECYT Iniciación project 11260176.  This work is supported by the China-Chile Joint Research Fund (CCJRF No.2301) and the Chinese Academy of Sciences South America Center for Astronomy (CASSACA) Key Research Project E52H540301. 
    FP acknowledges support from the MICINN under grant numbers PID2022-141915NB-C21 and PID2022-137779OB-C44.
    LZW is supported by the National Natural Science Foundation of China (NSFC) grants No. 12573050,  Scientific Research Foundation of Hainan Tropical Ocean University (NO.  RHDRCZK202622 ),  the Chinese Academy of Sciences South America Center for Astronomy (CASSACA) Key Research Project E52H540301, and  in part by the Chinese Academy of Sciences (CAS) through a grant to the CASSACA.
    This project has received funding from the European Research Council (ERC) under the European Union's Horizon Europe research and innovation programme (grant agreement No. 101221278, project OUTLIERS).
    D.A. also acknowledges financial support from the Spanish Ministry of Science and Innovation (MICINN) under the 2021 Ramón y Cajal program MICINN RYC2021-032609.
    This work is part of grant CEX2025-001609-S, awarded to the Instituto de Astrofísica de Canarias under the Severo Ochoa Centre of Excellence program and funded by MICIU/AEI/10.13039/501100011033. 
    ET gratefully acknowledges funding from ANID CATA-BASAL FB210003 and FONDECYT Regular 1241005 and 1250821. 
    The Liverpool Telescope is operated on the island of La Palma by Liverpool John Moores University in the Spanish Observatorio del Roque de los Muchachos of the Instituto de Astrofísica de Canarias with financial support from the UK Science and Technology Facilities Council. 
    We acknowledge the support by the National Astronomical Research Institute of Thailand under the project number TRTC12A\_003 and TRTC12B\_003. 
    This work made use of observations and services provided by XUANJI (Xinglong Universal Automatic Network for Joint transient Investigation), a distributed telescope network for high-cadence surveys of nearby galaxies and rapid follow-up of survey-detected transients. We acknowledge the XUANJI team and the participating observatories for the development. 
    We acknowledge the support of the staff of the Xinglong 2.16m and the Xinglong 60cm telescopes. This work was partially supported by National Astronomical Observatories, Chinese Academy of Sciences. 
    We acknowledge the support of Dr. Yinan Zhu for the observations of SN\,2025cfc. 
    We acknowledge the use of data and services provided by ATLAS, ZTF, and the Transient Name Server (TNS). This research has made use of NASA's Astrophysics Data System (ADS).
    The ZTF forced-photometry service was funded under the Heising-Simons Foundation grant \#12540303 (PI: Graham). 
    We also acknowledge the use of open-source software packages, including astropy \citep{2018AJ....156..123A,2022ApJ...935..167A}, AutoPhot \citep{autophot}, IRAF \citep{iraf}, SuperBol \citep{superbol} and SNEC \citep{SNEC}.
    Facilities: LT, TRT, XL-216, VLT, Swift, ATLAS, ZTF. 
    Software: astropy \citep{2018AJ....156..123A,2022ApJ...935..167A}, AutoPhot \citep{autophot}, IRAF \citep{iraf}, SuperBol \citep{superbol}, SNEC \citep{SNEC}, HEASoft \citep{HEAsoft}. 
\end{acknowledgements}

\bibliographystyle{aa}
\bibliography{sn2025cfc}

\begin{appendix}




\end{appendix}

\end{document}